\documentclass[11pt]{article}
\usepackage[letterpaper,margin=0.85in]{geometry}
\usepackage[T1]{fontenc}
\usepackage{lmodern,microtype,amsmath,amssymb,graphicx,booktabs,tabularx,authblk,natbib,caption,placeins}
\usepackage[hidelinks]{hyperref}
\usepackage{authblk}

\hypersetup{pdftitle={Compensating Radiative and Convective Harmonic Responses in Nonlinear MESA-RSP Models of Delta Cephei},pdfauthor={Zuhoor Elahi, Wafa Gull, Christopher Sirola}}
\newcommand{\pdc}{\ensuremath{\delta\,\mathrm{Cephei}}}
\newcommand{\plsun}{\ensuremath{L_\odot}}

\newcommand{\pnorm}[1]{\left\lVert #1\right\rVert_2}
\newcommand{\pdd}{\mathrm{d}}

\title{Compensating Radiative and Convective Harmonic Responses in Nonlinear MESA-RSP Models of Delta Cephei}
\author[1,2]{Zuhoor Elahi\thanks{Corresponding author: zuhoor.elahi@usm.edu}}
\author[1]{Wafa Gull}
\author[1]{Christopher Sirola}
\affil[1]{Department of Physics and Astronomy, University of Southern Mississippi, Hattiesburg, MS, USA}
\affil[2]{Department of Physics, University of Karachi, Karachi, Pakistan}
\date{}
\begin{document}
\maketitle
\begin{abstract}
We investigate harmonic compensation in a fixed family of nonlinear MESA-RSP models of $\delta$ Cephei. Three amplitude-matched grids exhibit strong interior third-harmonic cancellation. Symmetric $\pm1\%$ convective-flux interventions yield a net third-harmonic response of 1.09--1.19\% of the summed component norms in one mass window of the near-stationary model during cycles 5--8. Restoration reduces the principal component responses by approximately 90--92\% over four cycles. Refitted Johnson-$V$ data give $R_{31}=0.17686$, versus 0.00526 in the model; spectroscopy implies radius displacements of 4.63--4.76 $R_\odot$, versus 1.60 $R_\odot$, at the adopted projection factor. Photospheric response compensation is substantially weaker than interior compensation. Strict temporal convergence of the small residual and a causal explanation of the emergent morphology remain unestablished.
\end{abstract}

\section{Introduction}
Classical Cepheids provide a sensitive test of the interaction of compressible hydrodynamics, radiation, and convection. Their observable pulsation periods constrain a combination of structure and mean density, whereas the shapes of their light and velocity curves contain information about the nonlinear pulsation and its phase-dependent thermal response. Fourier descriptors are an established way to characterize the non-sinusoidal morphology of Cepheid light curves \cite{simonlee1981}. A fit to a period is therefore not a sufficient test of a nonlinear stellar model. This distinction matters not only for pulsation theory but also for the interpretation of Cepheids as distance indicators and stellar population tracers \cite{bono2024}. Hydrodynamic model grids relate light-curve structure to stellar parameters and convection prescriptions \cite{bono1999,bhardwaj2017,bellinger2020}.

The opacity mechanism in partially ionized envelope layers can drive radial oscillations, while convective heat transport, turbulent dissipation and the phase dependence of the work budget affect their growth and eventual amplitude. Time-dependent convection introduces coupling between the gas and turbulent energy reservoirs and between mechanical motion and energy fluxes. Early formulations of pulsation--convection coupling include \citet{stellingwerf1982,kuhfuss1986}; see \citet{kupka2017} for the broader limitations of low-dimensional convection closures. The RSP capability in MESA follows the convective hydrodynamic formulation of \citet{smolecmoskalik2008}; its numerical implementation and stellar microphysics infrastructure are described by \citet{paxton2019,jermyn2023}. In this framework the radiative and convective luminosities need not vary in phase. Their sum is the quantity that enters the transport budget, so a small total luminosity harmonic can coexist with large harmonics of the individual components. Neither the magnitude of one component nor the amplitude of the photospheric light curve alone distinguishes this possibility from genuinely weak component harmonics.

Comparisons of theoretical and observed Cepheids already demonstrate the importance of testing more than a period. \citet{natale2008} obtained simultaneous fits to the light, radius and velocity curves of \pdc, while interferometric and multi-observable analyses constrain the relation between spectroscopic velocities and radial displacements \cite{merand2005,merand2015}. Model-grid investigations have explored how the light-curve shape depends on wavelength, convective efficiency, composition and position in the instability strip \cite{bhardwaj2017,desomma2022,kurbah2023,marconi2024}. The present differential experiment complements these global calibration approaches: it examines the local complex transport response at fixed envelope inputs rather than searching for a best-fitting set of stellar parameters.

Our companion synthetic-photometry work \cite{elahi2026synthetic} and the earlier morphology assessment \cite{elahi2026morphology} motivate the present investigation. A separate fixed-model opacity experiment showed that changing the native opacity prescription affects period and amplitude growth without resolving the amplitude mismatch \cite{elahi2026opacity}. The present study reuses restart states of the nonlinear envelope sequence, but changes the question from photometric amplitude calibration to the structure and finite-time response of interior harmonics. We ask (i) whether strong cancellation is reproduced at comparable mechanical amplitudes across different radial grids, (ii) whether a small perturbation in the convective-flux coefficient produces compensating changes in the transport components, and (iii) how those responses change with pulsation state and after the coefficient is restored. We additionally compare the archived surface waveforms with refitted photometric and spectroscopic measurements and distinguish the baseline and intervention responses at the photosphere. We do not seek a new optimum convection coefficient or claim that the local cancellation quantitatively explains the surface discrepancy.

\section{Model and experimental design}\label{sec:design}
\subsection{Fixed-physics envelope family}
All principal calculations use the original native MESA-RSP executable (r24.08.1), rather than a modified hydrodynamic solver. The input mass, luminosity, and effective temperature specify the envelope construction; these are not cycle-averaged photospheric measurements. The fixed model parameters are listed in Table~\ref{tab:params}. The nonzero turbulent flux and convective flux terms are retained; turbulent pressure and radiative cooling of turbulent eddies are disabled by the selected coefficients. This restricts the interpretation to this model family. The adjustable coefficients are closure parameters, not directly measured material properties. In particular, the calibration study of \citet{kovacs2023} for RR Lyrae stars demonstrates the need to consider coupled convection parameters when interpreting radial-velocity fits; its fitted coefficients are not adopted as Cepheid calibrations here.
\begin{table}[htbp]
\centering\small
\caption{Fixed envelope parameters and convection controls. The value of $\alpha_c$ is changed only in the intervention arms.}\label{tab:params}
\begin{tabular}{@{}ll@{\qquad}ll@{}}\toprule
Input & Value & RSP coefficient & Value\\\midrule
$M/M_\odot$ & 5.0 & $\alpha$ (mixing length) & 1.5\\
$L/L_\odot$ & 2360 & $\alpha_m$ (eddy viscosity) & 0.6864\\
$T_{\rm eff}$ (K) & 6050 & $\alpha_c$ (convective flux) & 1.0\\
$X$ & 0.73 & $\alpha_s,\alpha_d$ & 1.0, 1.0\\
$Z$ & 0.007 & $\alpha_t$ (turbulent flux) & 0.095\\
Opacity prefixes & \texttt{a09}, \texttt{a09\_co} & $\alpha_p,\gamma_r$ & 0, 0\\
Low-$T$ opacity & \texttt{lowT\_fa05\_a09p} & Mesh sizes & 150, 200, 250\\\bottomrule
\end{tabular}
\end{table}

At the initial spatial comparison, the three grids were constructed with 40, 83, and 128 outer zones, respectively. The corresponding enclosed-mass coordinates of the actual innermost faces are close but not identical. We thus use the term \emph{spatial robustness} rather than a formal mesh-convergence result. At counter 704 the matched mechanical amplitudes are $|C_1(\ln R_{\rm phot})|\simeq0.01285$. The maximum relative separation in the sampled comparison is 0.227\%, below the declared 0.5\% amplitude-matching screen. A later 250-zone parent at counter 1984 and a much later parent at counter 4544 permit a state-dependent comparison without changing the envelope parameters. Counter 4544 corresponds to native model 5603756. Its preceding 64-cycle relative amplitude drift is 0.006489\%; we label it near-stationary, not a certified saturated limit cycle. Counters label integration checkpoints, not stellar evolutionary ages.

\subsection{Controlled experiments}
Table~\ref{tab:design} lists the principal groups. In each controlled intervention the two perturbed arms and the corresponding neutral arm start from the identical binary checkpoint. The intervention changes \texttt{RSP\_alfac} from 1.00 to either 0.99 or 1.01 while preserving other physical controls. At counter 4544 the original strict temporal-refinement gate was not satisfied; a distinct exploratory continuation at 4800 target steps was undertaken without altering its original limits. The 9600-step run is a diagnostic neutral run only. The three recovery arms start from their own terminal intervention states with $\alpha_c$ restored to 1.00, including a neutral restart control.
\begin{table}[htbp]
\centering\small
\caption{Principal experiment groups. The temporal targets denote nominal steps per cycle, not the exact adaptive step count. Individual interventions share the corresponding neutral parent.}\label{tab:design}
\begin{tabularx}{\linewidth}{@{}lrrlX@{}}\toprule
Parent counter & Zones & Cycles/arm & Targets & Arms / purpose\\\midrule
3958 &150&4&600,1200,2400&Neutral refinement; $\alpha_c=0.99,1.01$ at 2400\\
704&150/200/250&4&2400&Amplitude-matched spatial screen\\
704&250&4&4800&Neutral and $\pm1\%$ intervention\\
1984&250&4&2400,4800&Neutral thread control, refinement; $\pm1\%$ at 4800\\
4544&250&8&2400,4800,9600&Neutral; 9600 diagnostic with seven retries\\
4544&250&8&4800&Exploratory $\pm1\%$ intervention\\
4552&250&4&4800&Three restoration arms at $\alpha_c=1$\\\bottomrule
\end{tabularx}
\end{table}
The three states represent finite-amplitude samples along an integration sequence, not independent realizations. In particular, elapsed response cycles 2--4 are used for the matched three-state comparison, and cycles 5--8 for persistence at the near-stationary state. No inference of equilibrium response is made from either time window. The latest seven-arm campaign has 44 cycles and no retries; the additional 9600 diagnostic has eight cycles and seven retries. The previously completed late-state thread-control replay reproduced the transferred surface and quality tables at two threads, so concurrent execution was not treated as a new physical variable.

\section{Diagnostics and numerical screening}\label{sec:method}
\subsection{Complex Fourier representation}
Within each recorded cycle we define normalized phase from its elapsed time and cycle boundaries. For a real quantity $f$ we fit
\begin{equation}
 \begin{aligned}
 f(\phi)&=\bar f+\Re\left[\sum_{k=1}^{6} C_k(f)e^{2\pi i k\phi}\right],\\
 C_k&=a_k-i b_k,
 \end{aligned}
\end{equation}
where the cosine and sine coefficients $a_k,b_k$ are estimated simultaneously. Weights are half the sum of the adjacent periodic phase intervals, which accounts for nonuniform phase sampling. We analyze the first three harmonics; higher terms in the fit reduce leakage into the retained coefficients. Each cycle's complex coefficients are aligned by rotating by $e^{-ik\arg C_1(\ln R_{\rm phot})}$, so the radius fundamental maximum sets phase zero. This alignment does not imply that the full radius maximum or the light maximum occurs at phase zero. The amplitudes are semi-amplitudes, and $R_{k1}=|C_k|/|C_1|$; $\phi_{k1}=\arg C_k-k\arg C_1$ modulo $2\pi$ is a phase-invariant morphology descriptor. Native profiles are sampled at approximately 240 points per cycle (some runs have more). The declared sampling requirements were at least 128 profiles and a maximum gap of 0.03 in normalized phase.

\subsection{Transport identities and mass coordinates}
Let $L_r,L_c,L_t$ denote the native radiative, convective, and turbulent luminosity components. At interior native faces, after excluding the special outer boundary plotting substitutions, the recorded identity $L=L_r+L_c+L_t$ holds to floating-point precision. Its linear Fourier counterpart is
\begin{equation}\label{eq:sum}
 C_k(L)=C_k(L_r)+C_k(L_c)+C_k(L_t).
\end{equation}
The dimensionless remaining fraction at an individual face is
\begin{equation}\label{eq:eta}
 \eta_k=\frac{|C_k(L)|}{|C_k(L_r)|+|C_k(L_c)|+|C_k(L_t)|}.
\end{equation}
A value close to zero signifies destructive interference among complex harmonics. It does not measure the fraction of the star's total luminosity or of the energy transported during a cycle. A gross component amplitude of at least $100\plsun$ and $\eta_3<0.01$ define a strong-cancellation screening point; the threshold is an analysis choice, not a universal physical transition. Windows were constructed from the previously identified 150-zone cancellation groups, then held fixed in $x=\log_{10}(1-m/M)$, as listed in Table~\ref{tab:windows}. The primary spatial evidence is the native-node result, with a resolved-window screen of at least three nodes and two eligible strongly cancelling nodes. Where common-grid interpolation is used, complex component coefficients are interpolated before taking magnitudes and ratios, within the shared mass domain only. Cell-midpoint mass coordinates are used separately for the local flux-divergence diagnostic
\begin{equation}
 H_j=-\frac{L_{j,\rm out}-L_{j,\rm in}}{\Delta m}.
\end{equation}
$H_j$ is a specific transport heating/cooling contribution, not the full thermal energy equation.
\begin{table}[htbp]
\centering\small
\caption{Fixed outer-envelope mass windows. Thermodynamic ranges are from the three growth grids (cycle-averaged log temperature converted to K); the labels are not identifications of individual ionization zones.}\label{tab:windows}
\begin{tabular}{@{}lrrrr@{}}\toprule
Window & $x_{\min}$ & $x_{\max}$ & $T$ (K) & $\Gamma_1$\\\midrule
B1 & $-6.409862$ & $-6.338769$ & 5836--6507 & 1.430--1.546\\
B2 & $-6.263681$ & $-6.236941$ & 7892--8409 & 1.247--1.291\\
B3 & $-6.176513$ & $-6.143204$ & 10470--11710 & 1.184--1.196\\
B4 & $-6.101591$ & $-6.046636$ & 13730--15966 & 1.243--1.335\\\bottomrule
\end{tabular}
\end{table}

\subsection{Perturbation and recovery measures}
The centered odd finite response of component $j$ is
\begin{equation}
 D_{j,k}=\frac{C_{j,k}^{+}-C_{j,k}^{-}}{2},\qquad
 E_{j,k}=\frac{C_{j,k}^{+}+C_{j,k}^{-}}{2}-C_{j,k}^{0}.
\end{equation}
$D$ is a finite symmetric half-difference; $D/0.01$ is a centered finite-difference estimate of parameter sensitivity, not a derivative established in the zero-perturbation limit. $E$ is the even response and can diagnose departures from a symmetric response. For a fixed native-node window $W$, we define
\begin{equation}\label{eq:chi}
 \begin{aligned}
 \chi_k(W)&=\frac{\pnorm{D_{{\rm tot},k}}}{\pnorm{D_{r,k}}+\pnorm{D_{c,k}}+\pnorm{D_{t,k}}},\\
 \pnorm{D_{j,k}}&=\left(\sum_{i\in W}|D_{j,k,i}|^2\right)^{1/2}.
 \end{aligned}
\end{equation}
This is an unweighted vector norm within a specified node set, not a mass integral. The triangle inequality bounds it between zero and one for a nonzero denominator. It measures a different phenomenon from Eq.~\ref{eq:eta}: suppression of the net \emph{change} rather than of the original harmonic. We retain identical native-node subsets across the three 250-zone parents for the three-state comparison. For recovery, define $\mathcal P_{j,k}(n)=\pnorm{D_{j,k}^{\rm rec}(n)}/\pnorm{D_{j,k}^{\rm int}(8)}$. This does not quantify individual distances of both arms to a neutral attractor; a small odd response can also coexist with a common offset.

\subsection{Temporal comparison and sampled energy diagnostics}
We compare matched neutral cycles at successive temporal targets using $N_{j,k}=\pnorm{C_{j,k}^{\rm finer}-C_{j,k}^{\rm coarser}}$. For the near-stationary parent the two zero-retry neutrals (2400/4800) provide the primary numerical comparison, and the 4800/9600 difference is a secondary diagnostic with seven retries. We also report the larger of the two measured differences component by component. None of these is a confidence interval or a rigorous numerical error bound; the perturbation and recovery arms lack their own independent refinement sequences. The numerical gate used relative tolerances of 0.1\% for period, 0.5\% for the mechanical fundamental, 2\% for radiative and convective third-harmonic norms, and 10\% for the complex visual third harmonic; the absolute $\eta_3$ difference was required to be no larger than 0.001 at all screened nodes. Strong cancellation and numerical agreement are reported separately.

The sampled turbulent-energy balance uses the native exported specific turbulent energy $e_t$, turbulent luminosity, turbulent pressure $P_t$, coupling $C$, and eddy-viscous term $E_q$:
\begin{equation}
 \begin{aligned}
 \mathcal R_t&=\frac{\pdd e_t}{\pdd t}+\frac{L_{t,\rm out}-L_{t,\rm in}}{\Delta m}\\
 &\quad+P_t\frac{\pdd v}{\pdd t}-C-E_q,\quad v=1/\rho.
 \end{aligned}
\end{equation}
The residual is approximated using sampled native times and masses, normalized by the gross exchange. The pressure-loop proxy $W=\oint P\,\pdd v$ can independently be reconstructed by $W_k=\pi k\Im[C_k(P)C_k(v)^*]$ and integrated over the envelope mass. These diagnostics are consistency checks, not the exact native discrete energy budget. In particular, native time weighting, nonlinear solver residual normalization and the distinction between accepted and rejected steps are not reconstructed from profiles alone.

\subsection{Synthetic photometry and observational reference}
Synthetic photometry requires both a bolometric flux scale and a band-dependent atmosphere transformation \cite{casagrande2014}. The surface magnitudes use the archived MIST bolometric-correction transformation \cite{choi2016,dotter2016} into Bessell $V$ \cite{bessell1990}, $M_V=M_{\rm bol}-BC_V$, with $M_{\rm bol}=4.74-2.5\log_{10}(L/L_\odot)$. The archived interpolation uses effective temperature and $\log_{10}(GM/R_{\rm phot}^2)$ in cgs units at the adopted fixed metallicity table ($[\mathrm{Fe/H}]=-0.25$); no extrapolation is permitted. The gravity is a geometric gravity, not a spectroscopic or acceleration-corrected effective gravity. The transformation is applied before Fourier fitting; nonlinear transformations and cycle averaging need not commute. The visual amplitude refers to peak-to-peak magnitude variation and is not $2|C_1|$ when higher harmonics are present. We retain the historical Johnson-$V$ reference used in \citet{elahi2026morphology}, $P_{\rm obs}=5.366531$ d, $\Delta V=0.8390$ mag, $R_{21}=0.3401$, and $R_{31}=0.1943$. Two additional historical reductions provide a benchmark-sensitivity check, including the empirical template work \cite{elahi2026aavso_template}. Their observations may overlap; they are not independent datasets. We retain these reference values to document the original model sequence, and separately refit individual measurements for a matched-order comparison. The observations are reused from existing research archives rather than newly acquired or independent of the historical templates.

\subsection{Observational refitting and conditional uncertainty}\label{sec:obsfit}
The transferred AAVSO International Database export \cite{aavsoAID} contains 3772 Johnson-$V$ rows. We restrict the primary fit to the previously selected 242 rows spanning 355.09 d (about 66 pulsation cycles); the raw recent selection has 244 rows, all matched to the full export by rounded JD, magnitude and observer code. We do not combine visual estimates with instrumental $V$. The phase is $[(\mathrm{JD}-2460821.78432)/5.366531]\bmod 1$, retaining the archived JD convention without an independent time-standard conversion. The primary fit includes a free offset per observer (one reference offset fixed to zero), inverse-variance weights with a 0.020-mag uncertainty floor (missing errors assigned 0.030 mag), and at most eight iterations of residual rejection at the larger of three scaled median absolute deviations or 0.040 mag. We test equal weights, an uncertainty-selected subset, transformed and untransformed subsets, removal of each observer and order-six fits. The two previously omitted rows have magnitudes 6.283 and 6.365 at the same JD; they are retained in the all-row sensitivity experiment and rejected by the robust fit. We do not assign a cause to these outliers.

The spectroscopic comparison uses 103 HARPS-N 2015 measurements \cite{nardetto2017}, 24 HARPS-N 2019 measurements \cite{nardetto2024,nardetto2024corr}, and 290 of 310 HERMES measurements from the VELOCE release \cite{anderson2024,veloceData}. The 2015 VizieR table was parsed and cross-checked row by row against the processed inputs; the 2019 transcription was cross-checked against the transferred processed table, not independently against the publication. The 2015 velocities have no additional orbital correction; the 2019 velocities use the inherited published correction and the HERMES sample uses an inherited release-based orbit and inclusion mask. The HERMES raw-minus-orbit arithmetic was checked, but the original FITS file was not transferred. We retain each series' phase convention, testing printed phases for HARPS-N. The primary spectroscopic fits use equal exposure weights and a constant intercept; alternative harmonic orders, day weights and available selection/orbital treatments are sensitivity checks. We do not interpret differences between campaigns as intrinsic variability because the measurement operators and orbital treatments differ.

The primary comparison retains the first three harmonics of the mean radius-fundamental-aligned model waveform from native cycles 4548--4551, reconstructed from the archived higher-order coefficients; it does not constitute an independent order-three fit to the original native time series. Observational order-three fits use the same complex cosine convention as Sect.~\ref{sec:method}. Amplitudes are evaluated on a 1024-point periodic phase grid. For each primary sample we draw 10,000 resamples of populated pulsation-cycle blocks for photometry (51 blocks after clipping) or integer-BJD-day blocks for spectroscopy (37, 24, and 140 blocks, respectively). Robust selection and weights are held fixed, observer offsets are refitted, and rank-deficient or poorly conditioned fits (condition number above $10^5$) are rejected; all draws passed. We report marginal 2.5th and 97.5th percentiles, unwrapping phase differences about the estimate. The use of blocks rather than individual points is motivated by resampling methods for dependent observations \cite{kunsch1989}; our physically grouped, irregularly sampled blocks are not asserted to meet the stationarity and asymptotic assumptions of a general moving-block bootstrap. These are conditional sampling intervals, not simultaneous bands or a complete observational and numerical error budget.

For receding radial velocity $v_{\rm rad}$ and fitted systemic offset $v_\gamma$, the constant-projection-factor prescription is
\begin{equation}
 \begin{aligned}
 \frac{\pdd R}{\pdd t}&=-p(v_{\rm rad}-v_\gamma),\\
 C_{R,k}&=\frac{i p P}{2\pi k} C_{v,k},\quad k\geq1,
 \end{aligned}
 \label{eq:rvint}
\end{equation}
where the time units of $P$ and velocity are consistent. We use the same adopted period of 5.366531 d for all displacement scalings and $p=1.317$ as a scenario, not a measured value for these heterogeneous velocity operators. The radius derivative of the archived model waveform yields the corresponding receding velocity proxy $-\dot R/p$. We examine $1.20\leq p\leq1.45$ as a sensitivity range, not a confidence interval; projection factors depend on the velocity definition and on the relation between disk-integrated spectral velocities and the motion of the continuum photosphere \cite{merand2005,merand2015,nardetto2017}. No independent temperature observations or spectroscopic line-formation calculation enter this comparison.
\section{Results}\label{sec:results}
\subsection{Spatial robustness and unperturbed cancellation}
\begin{figure}[htbp]\centering\includegraphics[width=.83\linewidth]{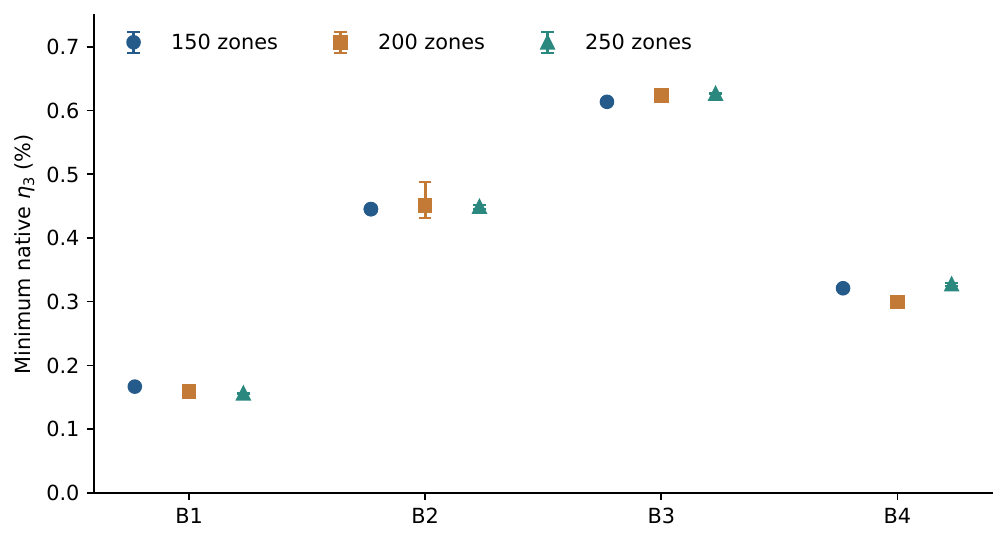}\caption{Third-harmonic cancellation at amplitude-matched growth states. Each marker is the mean of the per-cycle native-node minima across cycles 2--4; bars show the sampled range, not statistical errors. The open 150-zone B2 marker fails the three-node resolution screen.}\label{fig:spatial}\end{figure}

At the amplitude-matched growth state, B1, B3, and B4 pass the native-node screen on all three grids throughout the last three cycles. B2 contains only two native nodes in the 150-zone model and is excluded from the cross-grid resolved set. Figure~\ref{fig:spatial} shows the minima of the native cancellation fractions, averaged over cycles 2--4 with full cycle ranges. In B1 the mean minima are 0.1667\%, 0.1591\%, and 0.1563\% for the 150-, 200-, and 250-zone models, respectively. The effect is therefore present at different radial resolutions in fixed physical mass intervals, not solely at a particular native node label. The absolute width, detailed minimum location, and precise residual cannot be inferred to be grid-converged from these results.

\begin{figure}[htbp]\centering\includegraphics[width=.83\linewidth]{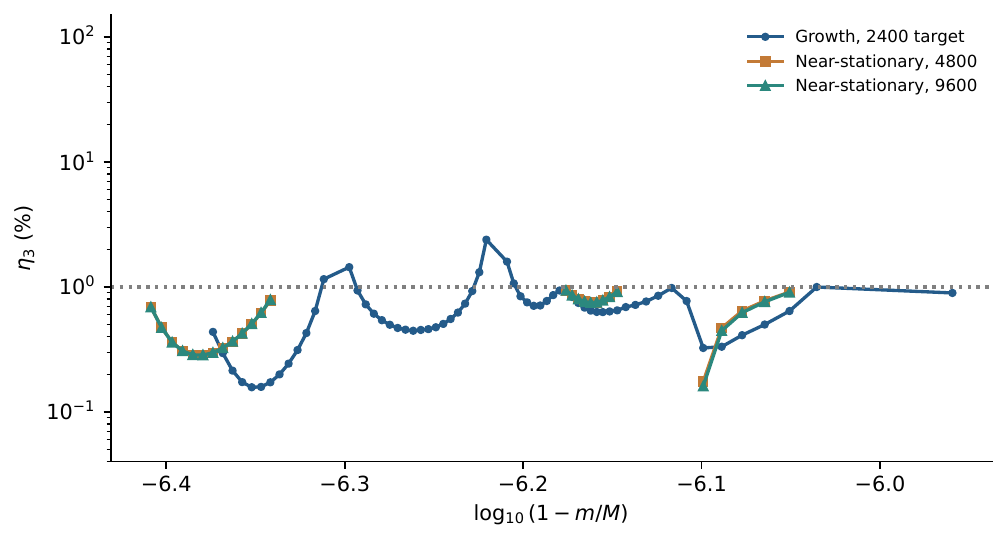}\caption{Native-node cancellation in the 250-zone growth model (cycle 4) and near-stationary model (cycle 4) at the indicated temporal targets. Growth curve includes eligible gross component amplitudes only; the near-stationary curves show the three preselected windows rather than a continuous radial profile. Lines are visual guides between native points. Dashed horizontal line: the 1\% strong-cancellation threshold.}\label{fig:native}\end{figure}

In the earlier 150-zone mature neutral diagnostic (counter 3958, order-eight fits averaged over four cycles), a particularly strong local example is near zone 24: the radiative and convective third-harmonic semi-amplitudes are about $337$ and $338\plsun$ and their phase separation is approximately $179.83^\circ$, leaving about $1.85\plsun$ in the resultant. The fixed-mass analysis extends this local observation to a broader set of physically matched windows. Figure~\ref{fig:native} illustrates native-node values for a growth cycle and the near-stationary neutral cycle at two temporal targets. In the 9600-step diagnostic all 216 node-cycle records (27 nodes over eight cycles) meet the strong-cancellation criterion in B1, B3 and B4. The corresponding remaining fractions range from 0.282--0.792\%, 0.745--0.939\%, and 0.144--0.910\%. The near-stationary result is not evidence of strict convergence.

\subsection{Temporal sensitivity and the failed strict screen}
\begin{figure}[htbp]\centering\includegraphics[width=.83\linewidth]{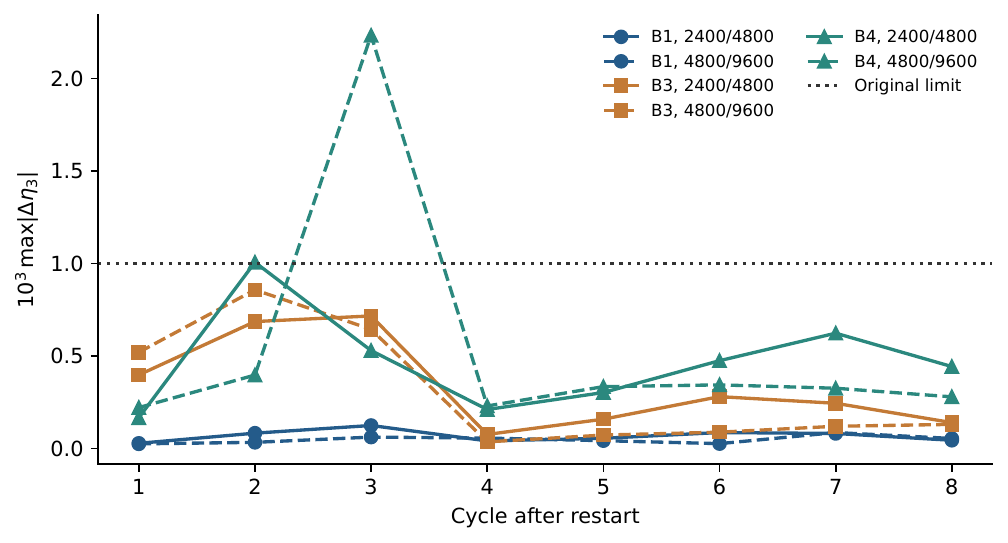}\caption{Near-stationary cancellation-index differences at successive temporal targets. Both comparisons exceed the original threshold in B4 once; the original gate is retained as failed. The other windows remain inside the specified tolerance on these neutral comparisons.}\label{fig:time}\end{figure}

The 150-zone 1200/2400 and the earlier and later 250-zone 2400/4800 comparisons passed their prescribed gates. At counter 4544, however, both 2400/4800 and 4800/9600 comparisons fail one of 24 cycle-by-window screens. The first fails in B4 cycle 2 and the second in B4 cycle 3 (Fig.~\ref{fig:time}). Although the other component and surface measures meet their specified numerical tolerances (Table~\ref{tab:time}), the cancellation index is sensitive to the subtraction of large nearly opposed components. At B4 native zone 139 in cycle 3, the two finer runs give gross component amplitudes of about 365.97 and $365.25\plsun$, with a phase separation near $179.49^\circ$ in both. The residual fraction changes from 0.4594\% to 0.6826\%. In this situation small amplitude or phase discrepancies can be amplified in the residual. The test does not isolate the source of those discrepancies (time integration, native output sampling, or phase fitting).
\begin{table}[htbp]\centering\small
\caption{Maximum measured temporal-refinement differences at counter 4544. Relative differences are percentages; the cancellation fraction difference is absolute. The 9600 run had seven retries.}\label{tab:time}
\begin{tabular}{@{}lrrr@{}}\toprule
Metric & 2400/4800 & 4800/9600 & Limit\\\midrule
Period (\%) &0.00354&0.00186&0.1\\
Mechanical amplitude (\%)&0.01158&0.00767&0.5\\
Radiative $C_3$ (\%)&0.11458&0.06885&2\\
Convective $C_3$ (\%)&0.11327&0.07309&2\\
Complex $V$ $C_3$ (\%)&2.34564&1.39743&10\\
$\max|\Delta\eta_3|$ &0.001006&0.002232&0.001\\\bottomrule
\end{tabular}
\end{table}
After inspecting these failures, we selected B1 and B3 as primary descriptive windows for the exploratory extension and retained B4 as a sensitivity window. This is a post hoc choice, not an independently registered selection. The strict gate is not retrospectively relaxed and no formal refinement certificate is assigned to any near-stationary intervention or recovery.
\subsection{State dependence and harmonic selectivity}
\begin{figure}[htbp]\centering\includegraphics[width=\linewidth]{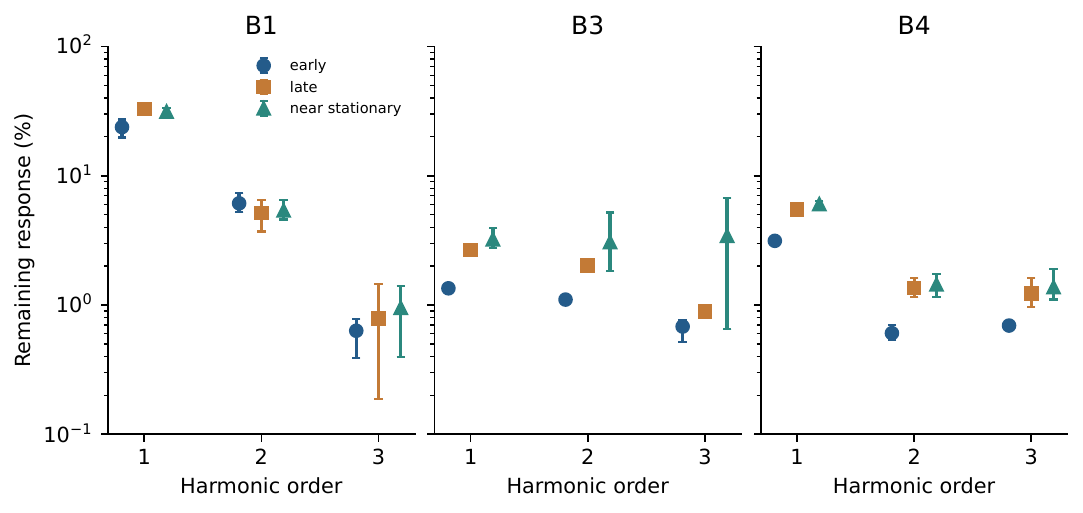}\caption{Three-state, fixed-native-node comparison of the remaining luminosity response fraction for harmonic orders 1--3. Points and bars show the mean and full range of cycles 2--4, not uncertainties. Identical node subsets are used for all states. The near-stationary state is exploratory; B4 is a sensitivity window.}\label{fig:states}\end{figure}

At counters 704 and 1984, the $\pm1\%$ interventions exhibit near-antiparallel radiative and convective third-harmonic responses. For example, in the early 250-zone experiments the last three cycle response angles are close to $180^\circ$ in all three windows. The response compensation can be compared on exactly the same native-node subsets: seven, nine, and five nodes in B1, B3, and B4 respectively. Figure~\ref{fig:states} shows the comparison of the first three harmonics over the common elapsed cycles 2--4. Higher harmonics are often more strongly compensated than the fundamental, but the ordering is not identical in all windows and states. The near-stationary B3 response in particular is transient, ranging from 0.652\% to 6.762\% over the matched early interval. Consequently, monotonic strengthening or weakening with amplitude is not established. By holding the node selection and elapsed response cycles fixed, this comparison reduces mesh-selection and time-window confounding, but the pulsation amplitude and secular evolution of the solution still covary.

\subsection{Eight-cycle interventions and flux-divergence compensation}
\begin{figure}[htbp]\centering\includegraphics[width=\linewidth]{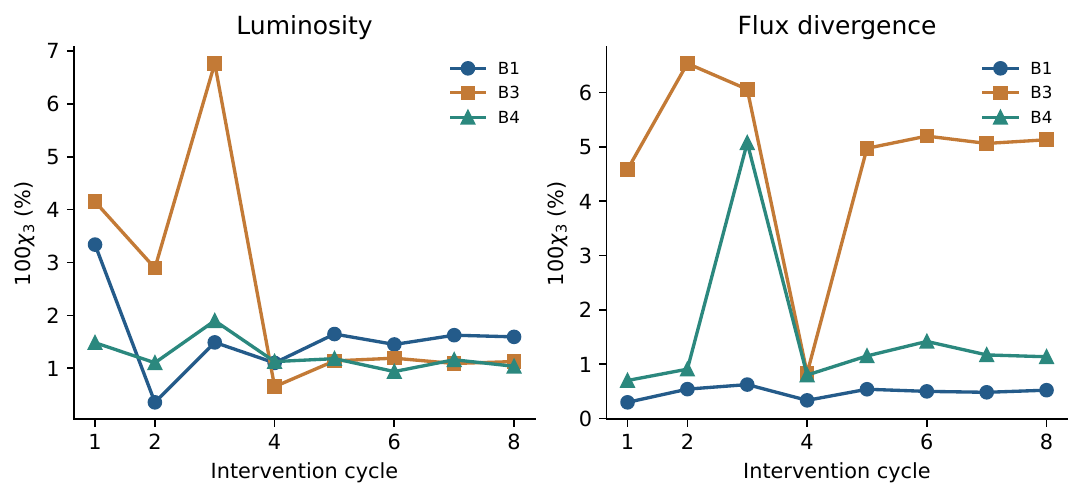}\caption{Remaining third-harmonic odd response during the eight-cycle near-stationary intervention for luminosity (left) and its local flux-divergence contributions (right). B4 remains a sensitivity region. Large early-cycle variations motivate reporting the late interval separately.}\label{fig:intervention}\end{figure}

The longer experiment tests whether the initially strong compensation persists beyond the first few cycles. Figure~\ref{fig:intervention} shows the near-stationary luminosity and flux-divergence response fractions. In cycles 5--8 the remaining third-harmonic luminosity response is 1.450--1.647\% in B1, 1.090--1.191\% in B3 and 0.938--1.182\% in B4. The latter is shown for sensitivity rather than strict certification. These values describe the norm of the net odd response relative to the summed individual response norms. Their complement is the degree of vector compensation, not the energy removed from the pulsation. The flux-divergence diagnostics demonstrate that the phenomenon is also relevant to local transport heating/cooling contributions, but do not close the total energy budget.

In B3 during cycles 5--8, the radiative response is 17.64--40.89 times its larger measured neutral refinement difference, and the convective response is 20.78--30.36 times its corresponding difference. The net luminosity response is only 0.39--0.51 times its own comparison scale. This juxtaposition is more informative than a small total harmonic alone: it indicates a measurable change in the large components, with a substantially compensated resultant. The measured differences are not guaranteed upper bounds on the error of the perturbation response. The inference is therefore bounded to the observed response of the simulated family. Eight cycles do not establish an equilibrium.

\subsection{Restoration and finite-time recovery}
\begin{figure}[htbp]\centering\includegraphics[width=\linewidth]{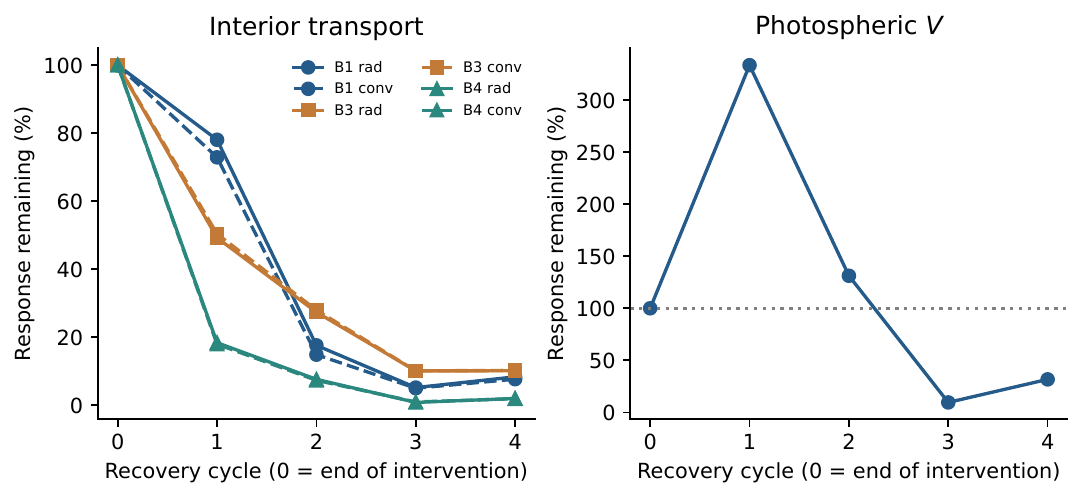}\caption{Finite-time recovery of the third-harmonic odd response. Values are normalized to each component's intervention cycle-8 magnitude (100\%). Left: individual interior radiative and convective responses. Right: visual magnitude harmonic response. The panels have different vertical scales.}\label{fig:recovery}\end{figure}

When the convection coefficient is restored to its original value, the radiative and convective third-harmonic response magnitudes decrease strongly (Fig.~\ref{fig:recovery}). After four cycles, the reductions relative to the intervention end are 91.65\% and 92.33\% in B1, and 89.86\% and 89.73\% in B3. B4 shows reductions of 98.00\% and 98.08\%. The surface response is not monotonic: the visual third-harmonic odd response increases initially to 333.6\% of its intervention-end value, then declines to 9.53\% by recovery cycle 3 and 31.67\% by cycle 4. The initial amplification is relative to an already small intervention-end response. It suggests transient readjustment of the envelope rather than instant return to its previous waveform. Since the recovery arms do not have a separate temporal-refinement comparator, these residuals and their time dependence remain descriptive. A decrease in the symmetric response alone cannot establish a unique attracting solution or prove that the individual perturbed states have returned to the neutral state.
\subsection{Sampled energy consistency}
For the seven-arm near-stationary campaign the full sampled-cadence absolute turbulent residual divided by gross exchange lies between 0.112\% and 0.507\%. The maximum polygon-versus-eight-harmonic pressure-loop difference relative to gross cellwise loop work is about 0.0146\%. These are useful checks on the diagnostic calculation. The sampled balance does not improve monotonically with timestep or diagnostic sampling density, and it cannot be used to establish energy-conservation convergence. A native-source audit identified the assembled time-centered energy terms; the candidate instrumentation was not integrated into these runs. We therefore make no claim of exact discrete energy or global energy certification.

\subsection{Emergent light-curve morphology}
\begin{figure}[htbp]\centering\includegraphics[width=\linewidth]{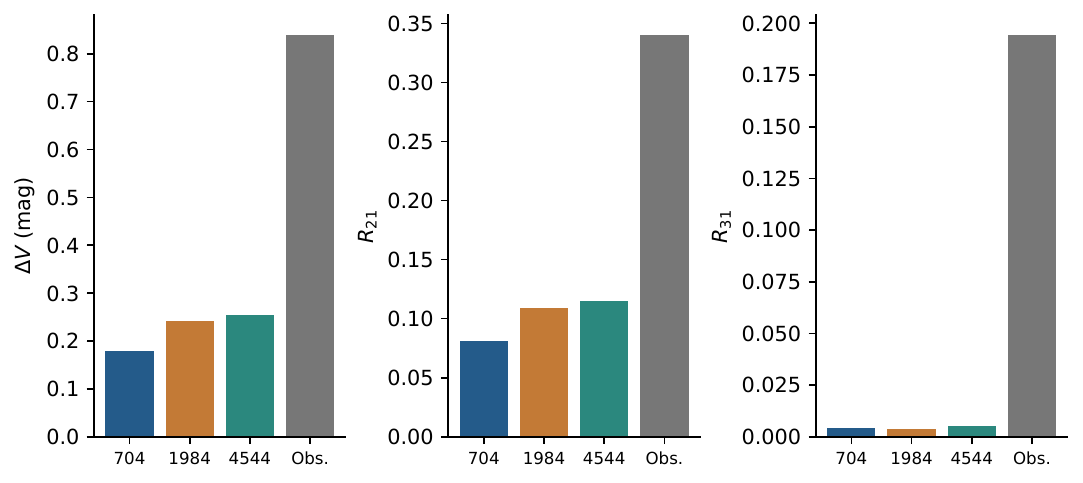}\caption{Neutral model photometric diagnostics at three starting counters versus the adopted historical observational reference. Model values correspond to Table~\ref{tab:V}. No individual observational measurements were refitted for this plot.}\label{fig:V}\end{figure}

\begin{figure}[htbp]\centering\includegraphics[width=.83\linewidth]{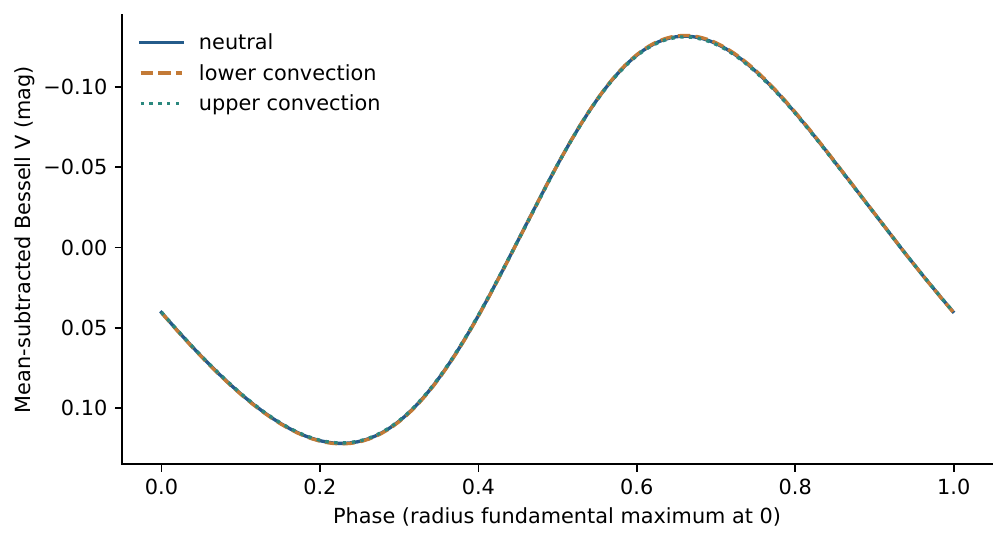}\caption{Model-only mean-subtracted three-harmonic reconstructions from the aligned coefficients of intervention cycles 5--8. The coefficients were estimated using the order-six fit; the first three are retained here to illustrate the weak morphology response.}\label{fig:waveform}\end{figure}

The synthetic photometric amplitude increases substantially along the sequence, while its third-harmonic ratio remains much smaller than the historical observed value (Table~\ref{tab:V} and Fig.~\ref{fig:V}). The late near-stationary neutral value reaches approximately 30.3\% of the adopted amplitude, 33.7\% of $R_{21}$, and 2.7\% of $R_{31}$. The three historical template reductions all lead to the same qualitative discrepancy; the observed/model ratios span about 3.28--3.36 for amplitude, 2.96--3.63 for $R_{21}$ and 29.4--36.9 for $R_{31}$ at the late neutral state. These ranges describe sensitivity to the adopted benchmark, not an observational uncertainty distribution.
\begin{table}[htbp]\centering\small
\caption{Synthetic Bessell $V$ morphology and historical Johnson $V$ benchmark. Means of cycles 2--4 for the early and late arms, and cycles 5--8 for the near-stationary arms.}\label{tab:V}
\begin{tabular}{@{}lrrrr@{}}\toprule
State & $\Delta V$ (mag)&$R_{21}$&$R_{31}$& Rise fraction\\\midrule
704 neutral&0.178110&0.080681&0.004110&0.4530\\
1984 neutral&0.241676&0.108826&0.003898&0.4338\\
4544 neutral&0.253937&0.114715&0.005264&0.4290\\
4544 $\alpha_c=0.99$&0.254695&0.114644&0.005434&0.4294\\
4544 $\alpha_c=1.01$&0.253192&0.114830&0.005074&0.4288\\
Historical observed&0.8390&0.3401&0.1943&0.2775\\\bottomrule
\end{tabular}
\end{table}
The latest symmetric visual third-harmonic response exceeds both neutral comparison scales in cycles 5--8, yet its magnitude is only 3.82--4.59\% of the already weak neutral third harmonic. Changing $\alpha_c$ by $\pm1\%$ does not resolve the morphology discrepancy. The first-three-harmonic reconstruction of the three near-stationary light curves is shown in Fig.~\ref{fig:waveform}. The curves retain nearly identical shapes, as expected from the small changes in amplitude ratios. The model harmonic phases are aligned to the radius fundamental, not observational maximum light, and the plotted curve is a truncated reconstruction, not the full native light curve.
\subsection{Conditional comparison with individual photometric and spectroscopic measurements}
We refitted the existing Johnson-$V$ time series and three spectroscopic datasets, rather than treating previously derived templates as independent observations. For the primary photometric selection, 242 measurements were available and 225 retained after observer-offset fitting and iterative robust rejection. The fixed-period three-harmonic fit gives $\Delta V=0.84891$ mag, $R_{21}=0.39379$, and $R_{31}=0.17686$. Resampling populated pulsation-cycle blocks (10,000 realizations, with the robust mask held fixed and observer offsets refitted) yields conditional 95\% percentile intervals of $[0.82466,0.87159]$ mag, $[0.37203,0.41791]$, and $[0.15205,0.20077]$, respectively. Restoring two unusually faint rows from the original 244-row selection does not change the robust three-harmonic point estimates. The first three harmonics retained from the phase-aligned mean of native cycles 4548--4551 give $\Delta V=0.25352$ mag, $R_{21}=0.11472$, and $R_{31}=0.005264$. The model reproduces about 3\% of the observational third-harmonic ratio, and the discrepancy persists under the tested observer, transformation, and Fourier-order choices. The matched-order reconstructed amplitude differs slightly from the previously reported native amplitude statistic; the two quantities should not be substituted for one another.

For the HARPS-N 2015, HARPS-N 2019, and HERMES series, three-harmonic fits give velocity amplitudes of 40.35, 40.70, and 39.57 km s$^{-1}$ and third-harmonic ratios of 0.2324, 0.1980, and 0.2286. The corresponding conditional day-block bootstrap intervals for $R_{31}$ are $[0.1825,0.3257]$, $[0.1391,0.3169]$, and $[0.2042,0.2502]$. At the adopted constant projection factor $p=1.317$, the integrated radius displacements are 4.720, 4.764, and 4.632 solar radii, compared with 1.600 solar radii for the model's reconstructed radius. The modeled receding velocity proxy, $-\dot R/p$, has a peak-to-peak amplitude of 11.65 km s$^{-1}$ and $R_{31}=0.01419$. The discrepancy is also present in this mechanical proxy, and cannot be attributed solely to the atmospheric magnitude transformation. The velocity proxy is not a synthetic spectroscopic measurement, and the observations have heterogeneous phase and orbital treatments. We do not infer an intrinsic change between observing epochs. The conditional intervals do not include model discretization error, calibration, orbit or ephemeris uncertainty, or projection-factor uncertainty.

\begin{table}[htbp]\centering\small
\caption{Matched retained-order morphology and conditional observational sampling intervals. Peak-to-peak units are mag for $V$ and km s$^{-1}$ for velocities; radius displacements are in $R_\odot$ and phases in radians. The model is held fixed. Phase intervals are locally unwrapped.}\label{tab:matched}
\begin{tabular}{@{}llrrl@{}}\toprule
Series & Diagnostic & Model & Observed & 95\% interval\\\midrule
Johnson $V$ & Peak-to-peak & 0.254 & 0.849 & [0.825, 0.872] \\
Johnson $V$ & $R_{21}$ & 0.11472 & 0.39379 & [0.37203, 0.41791] \\
Johnson $V$ & $R_{31}$ & 0.00526 & 0.17686 & [0.15205, 0.20077] \\
Johnson $V$ & $\phi_{21}$ & -1.92489 & -1.84581 & [-1.90412, -1.78409] \\
Johnson $V$ & $\phi_{31}$ & 2.62692 & 2.58752 & [2.46173, 2.70535] \\
HARPS-N 2015 & Peak-to-peak & 11.652 & 40.350 & [38.074, 43.749] \\
HARPS-N 2015 & $R_{21}$ & 0.13211 & 0.40924 & [0.35588, 0.49054] \\
HARPS-N 2015 & $R_{31}$ & 0.01419 & 0.23236 & [0.18246, 0.32568] \\
HARPS-N 2015 & $\phi_{21}$ & -1.63553 & -1.52240 & [-1.68156, -1.30661] \\
HARPS-N 2015 & $\phi_{31}$ & -3.00492 & -2.98541 & [-3.31207, -2.68772] \\
HARPS-N 2015 & $\Delta R$ & 1.600 & 4.720 & [4.425, 5.024] \\
HARPS-N 2019 & Peak-to-peak & 11.652 & 40.698 & [37.178, 46.859] \\
HARPS-N 2019 & $R_{21}$ & 0.13211 & 0.41323 & [0.34969, 0.50749] \\
HARPS-N 2019 & $R_{31}$ & 0.01419 & 0.19804 & [0.13912, 0.31695] \\
HARPS-N 2019 & $\phi_{21}$ & -1.63553 & -1.49508 & [-1.68234, -1.28492] \\
HARPS-N 2019 & $\phi_{31}$ & -3.00492 & -2.91932 & [-3.29836, -2.41758] \\
HARPS-N 2019 & $\Delta R$ & 1.600 & 4.764 & [4.473, 5.258] \\
HERMES & Peak-to-peak & 11.652 & 39.573 & [38.357, 40.881] \\
HERMES & $R_{21}$ & 0.13211 & 0.40963 & [0.38894, 0.43144] \\
HERMES & $R_{31}$ & 0.01419 & 0.22863 & [0.20421, 0.25019] \\
HERMES & $\phi_{21}$ & -1.63553 & -1.61285 & [-1.66725, -1.55093] \\
HERMES & $\phi_{31}$ & -3.00492 & -3.11089 & [-3.21941, -3.00818] \\
HERMES & $\Delta R$ & 1.600 & 4.632 & [4.538, 4.740] \\
\bottomrule\end{tabular}
\end{table}
\begin{figure}[htbp]\centering\includegraphics[width=\linewidth]{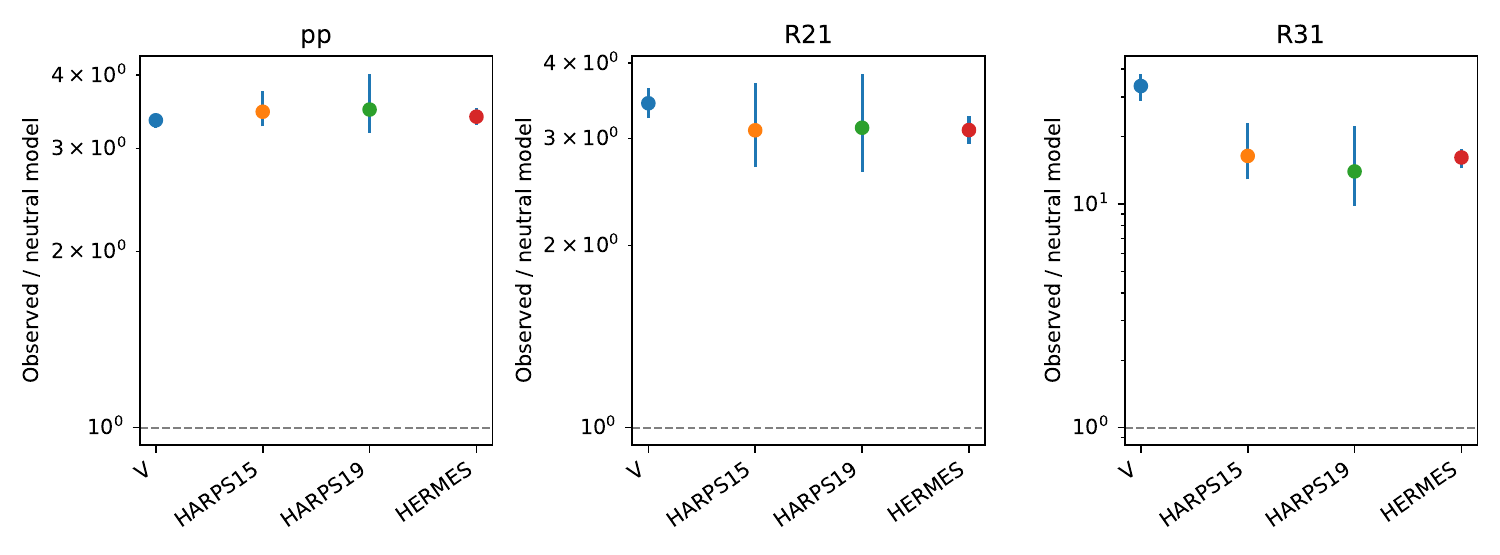}
\caption{Observed-to-model ratios for peak-to-peak amplitude and the first two relative harmonic amplitudes. Points show matched retained-order estimates; intervals are observational block-bootstrap percentiles only. The dashed line marks equality.}\label{fig:matched}
\end{figure}
Table~\ref{tab:matched} and Fig.~\ref{fig:matched} summarize the matched-order comparisons. Even the lower conditional Johnson-$V$ $R_{31}$ bound is about 29 times the model ratio. The relative Fourier phase point estimates are generally much closer than the amplitudes: the wrapped model-minus-observed phase differences in $V$ are $-0.079$ and $+0.039$ rad for $\phi_{21}$ and $\phi_{31}$. Some model phases fall outside the conditional intervals; small model third harmonics also make phase estimates sensitive to numerical differences. These are within-observable shape descriptors, not measured absolute lags between spectroscopy and photometry.

\begin{figure}[htbp]\centering\includegraphics[width=.72\linewidth]{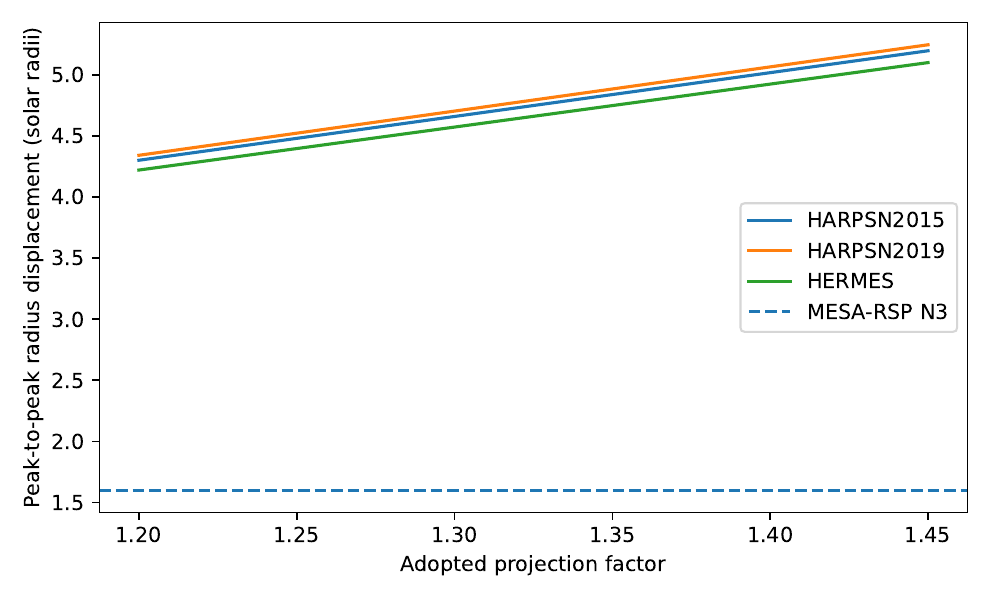}
\caption{Radius-displacement sensitivity to the adopted constant projection factor. Curves use the three-harmonic spectroscopic fits and the common period; the horizontal line is the reconstructed model radius variation. This is a scenario sweep, not a probability interval.}\label{fig:projection}
\end{figure}

The inferred radius amplitude is linear in the assumed constant $p$. Across the chosen range (Fig.~\ref{fig:projection}), none of the three inferred displacements approaches 1.60 $R_\odot$. Matching that amplitude would require $p\simeq0.442$--$0.455$ under this prescription. A constant factor cannot alter velocity harmonic ratios; phase-dependent line formation is not constrained by this experiment.

\subsection{Surface baseline and perturbation harmonic identities}
For a common linear Fourier operator applied to logarithmic surface quantities, the exact Stefan--Boltzmann identity gives $C_{\ln L,k}=2C_{\ln R,k}+4C_{\ln T,k}$. The magnitude identity gives $C_{V,k}=C_{\mathrm{bol},k}-C_{BC_V,k}$. In the neutral four-cycle mean, the third-harmonic resultant retains 64.89\% of the summed radius and temperature term magnitudes, and the visual magnitude resultant retains 73.72\% of the summed bolometric and negative bolometric-correction term magnitudes. These are algebraic decompositions, not energy conservation tests.

The same identities apply to the odd response, defined as half the difference between the upper and lower convection-parameter arms. In intervention cycles 5--8, the third-harmonic logarithmic luminosity odd response retains 89.49--97.14\% of the summed radius and temperature odd-response magnitudes, while the visual odd response retains 84.64--87.93\% of its summed bolometric and correction odd-response magnitudes. Thus the strong local radiative--convective response compensation and the photospheric response do not exhibit the same normalized compensation. These comparisons refer to distinct quantities; they do not establish a direct transfer mechanism from the selected interior windows to the emergent waveform. The weak mechanical variation, weak higher harmonics, and surface algebra support a broader diagnostic interpretation rather than a uniquely identified causal mechanism.

\begin{figure}[htbp]\centering\includegraphics[width=.76\linewidth]{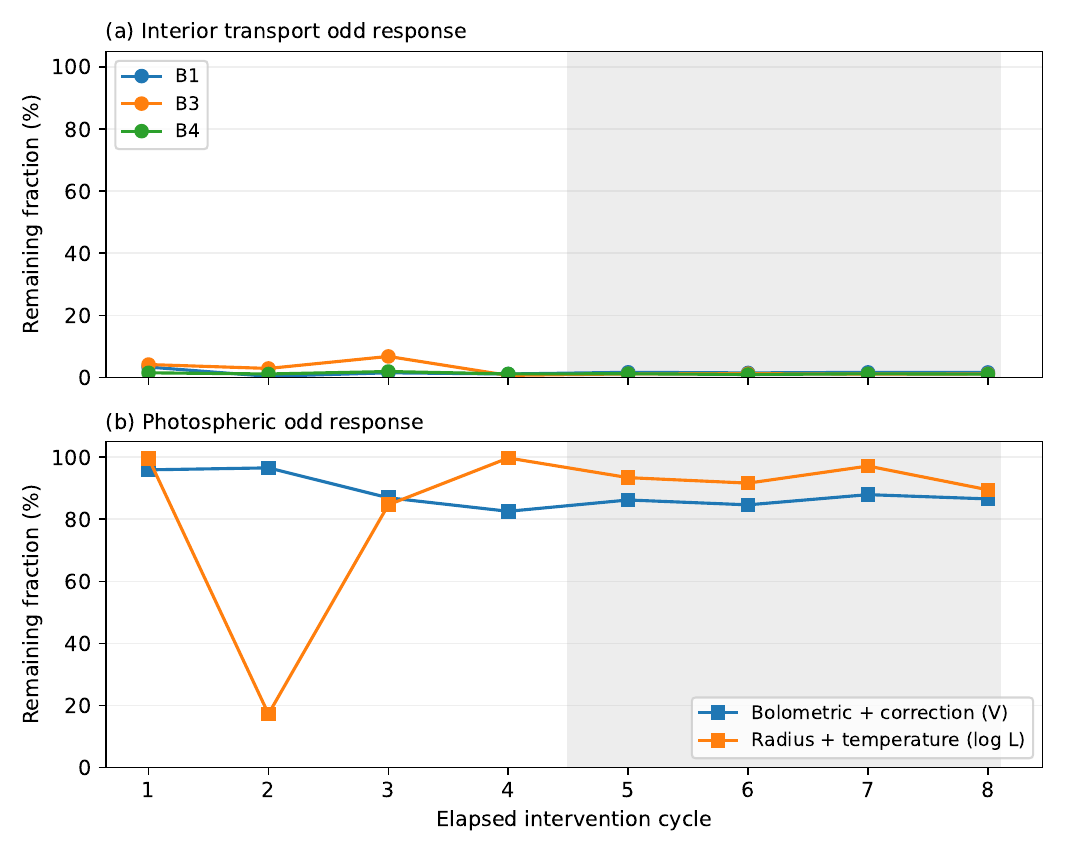}
\caption{Third-harmonic remaining fraction, using each diagnostic's own summed component magnitudes. Interior curves show the windowwise norm ratio for the odd response; surface curves show the scalar complex odd-response ratios. The two panels have the same percentage scale but represent different quantities, not successive stages of a conserved energy budget.}\label{fig:surface_response}
\end{figure}
Figure~\ref{fig:surface_response} demonstrates that the near-complete local interior compensation is not reproduced by the late photospheric odd-response ratios. The comparison does not constitute a transfer function or a mass-localized causal intervention.

\section{Discussion}\label{sec:discussion}
\subsection{Why the response measure matters}
The identities in Eqs.~\ref{eq:sum}--\ref{eq:chi} separate two questions that a surface morphology test alone cannot answer. First, is a small harmonic of the total luminosity attributable to small component harmonics or to their destructive interference? Second, does a physical intervention that changes the convective response lead to a similarly large change in the resultant transport? Here both the unperturbed cancellation and the compensation of the odd response are found. The model can display a strong individual convective-flux response without a commensurate total-luminosity response because the radiative component changes in nearly the opposing complex direction. This is a local diagnostic explanation of a weak transport resultant, not a complete mechanism for the emergent magnitude waveform.

The need to resolve phase as well as magnitude is also motivated by multidimensional Cepheid calculations. \citet{mundprecht2015} found that convection changes substantially during a cycle and that the convective flux predicted by simple closures is sensitive to location and phase. Their flux and work-integral comparisons concern the fidelity of the convection closure; the present complex-response ratio instead measures interference among the luminosity components of one such closure. Agreement in that ratio would not establish that the separate fluxes are physically correct. Recent hydrodynamic studies of deeper Cepheid convective shells and overshooting \cite{stuck2025} further illustrate why a fixed one-dimensional parameterization should not be extrapolated indiscriminately to other envelope regions.

The sensitivity of the residual follows from elementary norm bounds. If $S=\sum_j C_j$, $G=\sum_j |C_j|$, and $\delta C_j$ are differences between two coefficient sets, then $|\delta S|\leq\sum_j|\delta C_j|$. For small differences, $\delta\eta$ is controlled by the change of the resultant divided by $G$ and by the fractional change in $G$. However the relative sensitivity of a small nonzero $S$ can scale as $1/\eta$. Thus agreement of the larger component amplitudes does not guarantee accurate relative agreement of a small residual. The B4 failure is scientifically useful evidence of precisely this distinction; it cannot be dismissed simply because both runs exhibit strong cancellation. A study of the origin of the residual differences would require independent variation of profile cadence, time integration and potentially native solver diagnostics.

\subsection{Relation to previous Cepheid morphology studies}
The amplitude deficit in the present envelope is not a generic failure of nonlinear pulsation theory. The fits of \citet{natale2008} show that a differently calibrated hydrodynamic model can reproduce several observables of the same star much more closely. The relevant contrast is between model families and their calibration objectives, not between the observational datasets alone. The present experiment fixes mass, luminosity, composition and most convection coefficients; it cannot determine which combination of these inputs accounts for the difference. A common-observable comparison under consistent atmosphere and velocity operators would be needed to isolate the effects of the different prescriptions.

The direction of a morphology discrepancy can itself depend on model choice. \citet{bhardwaj2017} found optical Fourier amplitude ratios that were too large in portions of their theoretical grid and examined the effect of increased convective efficiency; our selected envelope instead has particularly weak higher harmonics. The MESA-RSP comparison of \citet{kurbah2023} likewise uses phase-dependent diagnostics across a population of Cepheids, whereas our intervention probes a finite-time response of a single envelope. The broader model grids of \citet{desomma2022,marconi2024} illustrate how composition, the mass--luminosity relation and convection influence pulsation morphology. These comparisons motivate a distinction between local differential sensitivity and global parameter calibration. The observed deficits in this study do not imply that reducing or increasing $\alpha_c$ alone would recover the observed waveform.

The near-stationary label is also distinct from stability of a nonlinear pulsation solution. Amplitude-equation and Floquet analyses of convective pulsation models \cite{kollath2002} provide a framework for examining modal stability beyond the monitoring of amplitude drift. We have not carried out such an analysis for this family. The late recovery experiment measures a finite-time relaxation of selected harmonics, not the spectrum of perturbations of a periodic orbit.

\subsection{Thermodynamic interpretation and limitations}
The sampled temperature and $\Gamma_1$ ranges place the selected windows in thermodynamically nontrivial parts of the outer envelope. The depressed $\Gamma_1$ of B3 is compatible with a region where partial ionization and thermal coupling are important, but the diagnostic data do not supply species-resolved ionization fractions. We therefore avoid assigning the windows definite hydrogen or helium ionization identities. The response to $\alpha_c$ includes adjustment of the entire coupled model; it is not an intervention restricted to one mass window and does not isolate a unique local causal pathway. At the photosphere the flux transformation also mixes the luminosity, temperature and gravity variations, so even a strong interior compensation does not by itself prove suppression of the emergent third harmonic. The recovery experiment reveals different response times for interior and surface diagnostics. The new surface identities and the velocity proxy add evidence that the weak emergent morphology is not solely an atmospheric transformation effect. The exact logarithmic and magnitude decompositions describe algebraic interference at the photosphere, but their residuals do not certify energy conservation. The modest late photospheric odd-response compensation, compared with strong interior compensation, cautions against identifying the latter as the direct cause of the former. A targeted experiment with separately controlled transport, refined perturbed arms and native work-budget measurements would be needed to test that link.

The principal limitations are the single fixed-physics envelope family, nonidentical inner boundaries between grids, finite response durations, post hoc choice of primary descriptive windows, failed strict near-stationary numerical screens and absence of independent perturbed/recovery refinement. The 9600 diagnostic includes retries and cannot be treated as a certified reference. The near-stationary state has small secular drift but is not certified to be an attracting saturated limit cycle. We do not infer general Cepheid behavior, a universal harmonic damping law, or the optimal value of any convection parameter. Individual observational series have now been refitted, but calibration, timing, ephemeris, orbital and selection systematics are not fully propagated. The resampling treats blocks as independent and holds the robust mask fixed; serial dependence and cross-instrument covariance remain unmodeled. The model coefficients are fixed in the observational comparisons; their numerical uncertainties are not included. The spectroscopic provenance audit is partial, particularly the 2019 transcription and HERMES original FITS and orbit. A spectroscopic velocity comparison additionally requires an appropriate projection factor and a distinction between the motion of a photospheric radius and line-forming material. A derivative of the reconstructed radius is only a velocity proxy. No direct spectroscopic forward model is claimed here. A joint treatment of interferometry, photometry and spectroscopy, as in \citet{merand2015}, would be a useful independent test of the modeled radius--temperature relationship, provided that the adopted atmosphere and projection-factor treatments are consistent. It would not replace a native work-budget and convergence analysis of the interior response.

\section{Conclusions}
Within a fixed MESA-RSP envelope family for \pdc, we find:
\begin{enumerate}
\item Three resolved physical mass windows exhibit strong third-harmonic luminosity cancellation on 150-, 200-, and 250-zone amplitude-matched growth grids. The physical cancellation persists at a near-stationary state, though strict convergence of its residual is not demonstrated.
\item Controlled symmetric convective-flux changes produce large and nearly compensating radiative and convective harmonic responses. In the near-stationary B3 window the resultant is approximately 1.09--1.19\% of the gross response in cycles 5--8, while the individual responses exceed the measured temporal comparison scales. These are exploratory finite-time results.
\item Restoring the parameter strongly reduces the interior odd response over four cycles, but the photospheric response first increases and then declines. This is not a certificate of recovery to a unique attractor.
\item Matched retained-order comparisons confirm severe photometric and mechanical-proxy morphology deficits. The modeled $V$-band $R_{31}$ is about 3\% of the newly refitted observational estimate, and the reconstructed radius amplitude is about one third of the spectroscopic inference at the adopted constant $p$. These comparisons are conditional on the model reconstruction and observational treatments.
\item Surface baseline radius--temperature and bolometric-correction terms partly compensate, but their late odd-response compensation is much weaker than that measured in the selected interior windows. Local transport compensation is a diagnostic, not a proven causal explanation of the surface discrepancy.
\end{enumerate}
\noindent The contribution is the quantitative separation of baseline cancellation, response compensation, and finite-time recovery. More extensive numerical and observational tests should address those distinctions rather than simply search for a period-matched model.

\section*{Data and Code Availability}
Compact numerical evidence, derived tables, and analysis scripts used to generate the reported figures and statistical reductions are retained in the authors' research archives and may be requested from the corresponding author. These materials are not a stand-alone MESA rerun archive. The simulations use MESA release r24.08.1 and its RSP module. Complete native histories, restart models, inlists and runtime provenance are retained separately. The observational inputs originate from the AAVSO International Database and the spectroscopic studies cited herein; access and redistribution are subject to the respective providers' conditions. The original HERMES FITS file was not included in the analysis inputs.

\section*{Facilities}
AAVSO International Database; HARPS-N (Telescopio Nazionale Galileo); HERMES (Mercator Telescope); CDS VizieR.

\section*{Acknowledgments}
We acknowledge the MESA development community and the AAVSO observer community for photometric measurements made available through the AAVSO International Database. We acknowledge the HARPS-N and VELOCE teams for the spectroscopic data used in the comparisons, and CDS VizieR for the 2015 table.

\section*{Artificial Intelligence Use}
AI was used to assist with the analysis-code development, data processing, Fourier and bootstrap analyses, figure and table preparation, manuscript drafting, and LaTeX formatting. The numerical stellar pulsation calculations use the native MESA-RSP solver.

enewcommand{\bibfont}{\small}
\setlength{\bibsep}{3pt}
\bibliographystyle{aasjournal}
\bibliography{references}
\end{document}